%% file: main.tex
\documentclass[sigconf,nonacm,balance=false]{acmart}
\input{tex/00_preamble}
\setcopyright{none}

\begin{document}
\title[Error Bounds Choose the Representation in Scientific Data Compression]{Error Bounds Choose the Representation\texorpdfstring{\\}{ }in Scientific Data Compression}
\input{author}

\begin{abstract}
Error-bounded lossy compression reduces the storage and I/O costs of data from scientific simulations and instruments. Users, quantity-of-interest frameworks, and tuners typically treat the error bound as an accuracy constraint. We show that it also determines the data representation, including which values a compressor can reproduce exactly. High-throughput compressors such as cuSZp3, cuSZ, and FSZ round values to a lattice whose spacing is twice the error bound. All occurrences of a repeated value, such as a pure-phase density or an ambient pressure, therefore share the same rounding error. This error accumulates in totals, biases means, and can alter the course of a restarted simulation. In a Basilisk simulation, a bubble rose 16\% more slowly after eight restarts from quantized checkpoints than in the corresponding run with uncompressed checkpoints. Across nine compressors, we identify and model five mechanisms by which the error bound affects accuracy and compressed size. Our meta-compressor, BloomBound, uses these models and a small sample of the data to refine the bound without trial compression or format changes. To reduce bias, it tightens the bound by at most 1\% to align the lattice with frequently occurring values. The median decision time on the GPU was under 15 microseconds. On cuSZp3, FSZ, and PFPL, the alignment rule adjusted the bound in 174 of 780 cases. In these cases, PSNR increased by 8.4 dB on average and by up to 26.2 dB. Compressed size changed by less than 0.1\% in 171 of the 174 cases on cuSZp3. Across 25 fields with repeated or nearly repeated values, the median absolute bias in the domain mean fell from 0.16 to 0.005 times the requested bound. In MFC, Athena++, and Basilisk, BloomBound reduced errors in selected physical quantities by factors of 11 to 10,500 after up to 30 restarts.
\end{abstract}

\keywords{Error-bounded lossy compression, quantization bias, scientific data, checkpoint and restart}
\maketitle

\input{tex/01_Introduction}
\input{tex/02_Background}
\input{tex/03_Characterization}
\input{tex/04_Design}
\input{tex/05_Experiment}
\input{tex/06_conclusion}
\input{tex/07_acknowledge}

\setlength{\bibsep}{4pt plus 1pt minus 1pt}
\raggedbottom
\bibliographystyle{ACM-Reference-Format}
\bibliography{refs}

\end{document}

%% file: tex/00_preamble.tex
\usepackage{amsmath,amsthm}
\usepackage{graphicx,xcolor}
\usepackage{booktabs,multirow,tabularx}
\usepackage{caption,subcaption}
\usepackage{enumitem}
\usepackage[ruled,linesnumbered,norelsize]{algorithm2e}
\usepackage{tikz}
\usetikzlibrary{arrows.meta,positioning,fit,backgrounds,calc}

\input{tex/sysname.tex}
\newcommand{\eo}{e_0}
\newcommand{\ep}{e'}
\newcommand{\round}{\operatorname{round}}
\newcommand{\frc}{\operatorname{frac}}

%% file: tex/sysname.tex
\newcommand{\sysnameplain}{BloomBound}
\newcommand{\sysname}{\mbox{\textsf{\sysnameplain}}}

%% file: author.tex
\author{Youyuan Liu}
\affiliation{\institution{Temple University}\city{Philadelphia}\country{USA}}
\email{youyuan.liu@temple.edu}

\author{Yongliang Wu}
\affiliation{\institution{University of Illinois Urbana-Champaign}\city{Urbana}\country{USA}}
\email{wu152@illinois.edu}

\author{Taolue Yang}
\affiliation{\institution{Temple University}\city{Philadelphia}\country{USA}}
\email{taolue.yang@temple.edu}

\author{Bo Jiang}
\affiliation{\institution{Temple University}\city{Philadelphia}\country{USA}}
\email{bo.jiang@temple.edu}

\author{Qi Chen}
\affiliation{\institution{Temple University}\city{Philadelphia}\country{USA}}
\email{qi.chen0004@temple.edu}

\author{Robert Underwood}
\affiliation{\institution{Argonne National Laboratory}\city{Lemont}\country{USA}}
\email{runderwood@anl.gov}

\author{Sian Jin}
\affiliation{\institution{Temple University}\city{Philadelphia}\country{USA}}
\email{sian.jin@temple.edu}

\renewcommand{\shortauthors}{Liu et al.}

%% file: tex/01_Introduction.tex
\section{Introduction}
\label{sec:introduction}

\begin{figure}[t]
  \centering
  \includegraphics{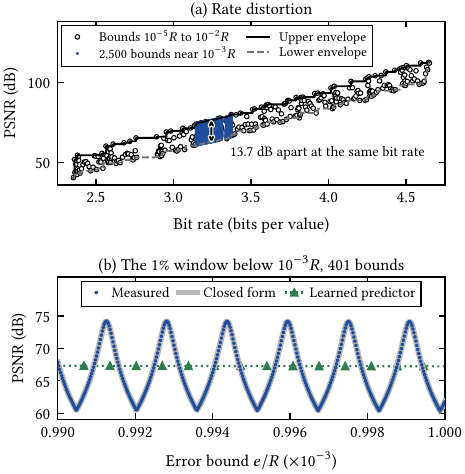}
  \caption{At the same bit rate, a bound less than 1\% away improves the PSNR by up to 13.7 dB. cuSZp3 (outlier mode, Section~\ref{sec:method}) on Hurricane CLOUD (log10), with 88\% of the values equal to one value $c$ ($R$: value range). (a) Rate distortion of a sweep with 32 bounds per octave from $10^{-5}R$ to $10^{-2}R$ (circles) and of 2,500 bounds between 0.5 and $1\times10^{-3}R$ (blue). (b) Zoom into the top 1\% of the blue bounds: within 1\% of the bound the bit rate changes by 0.035\%, while the PSNR of 401 bounds oscillates over 13.8\,dB with the fractional part of $c/2e$; a closed-form model fits every point, and the learned predictor, a DeepCQ-style network~\cite{DeepCQ} trained on coarse sweeps, stays flat.}
  \label{fig:window}
  \Description{The rate-distortion curve widens into a band. In a narrow interval of bounds, the measured PSNR and the model oscillate together while the learned prediction stays nearly flat.}
\end{figure}

Scientific simulations on GPU-accelerated supercomputers produce data faster than storage systems and networks can absorb it. A trillion-particle run of the parallel cosmology simulation HACC writes petabytes over hundreds of snapshots~\cite{HACC}, and another parallel cosmology simulation Nyx writes 2.8\,TB per snapshot at $4096^3$ cells~\cite{nyx,almgren2013nyx}. Lossless compression reduces such floating-point data by only about a factor of two~\cite{di2016fast}, so error-bounded lossy compression has become a popular choice in the HPC community to relieve the I/O and storage bottleneck~\cite{cappello2019use, son2014data,whattosupport}: the user sets an absolute error bound $\eo$, and the compressor guarantees that every reconstructed value stays within $\eo$ of the original. Parallel I/O libraries apply compressors such as SZ3~\cite{sz3}, ZFP~\cite{zfp}, SPERR~\cite{SPERR} and MGARD-X~\cite{Liang2022MGARD} to the block of each rank~\cite{hdf5filter-sz, lofstead2008flexible}, and GPU compressors such as cuSZ~\cite{tian2020cusz}, cuSZp3~\cite{huang2023cuszp, cuSZp3} and FSZ~\cite{FSZ} compress data in situ on the accelerators that produce it~\cite{jin2022accelerating}.

The bound comes from the user or from tools that derive it from tolerances on quantities of interest (QoIs)~\cite{qpet, Jiao2022, mgard-qoi, TOPIQ}, predict the ratio and quality it produces~\cite{2020WangTPDS, zPerf, jin2022improving, DeepCQ} or search for one that meets a target~\cite{FRaZ, OptZConfig, FXRZ, tao2018fixedpsnr, LOCAA}. Predictors and tuners treat the size and PSNR of the output as smooth, monotone functions of $\log e$, the picture that a handful of tested bounds suggests. At fine scale, however, the response is neither smooth nor random~\cite{FRaZ}. For the Hurricane CLOUD field compressed with cuSZp3 (Figure~\ref{fig:window}), the best and the worst bound near $10^{-3}R$ lie up to 13.7\,dB apart at the same bit rate, where $R$ is the value range, and within 1\% of the bound the PSNR swings periodically between 60.4 and 74.2\,dB while the size changes by less than 0.04\%. In this field 88\% of the values equal the floor of the log transform. cuSZp3 rounds every value to the lattice $2e\mathbb{Z}$, so these values share one error, which sweeps from zero to the full bound as the lattice moves with $e$. More generally, the bound also selects how the compressor represents the data, which we call its \emph{representation}: the lattice to which it rounds values, the bit width of each block, the configuration of its internal tuner and the floating-point rounding of each reconstruction (Section~\ref{sec:characterization}).

Simulation output often holds large groups of exactly or nearly repeated values, such as pure fluids, ambient states, land and ocean fractions, fill values and log floors. All values in such a group receive nearly the same error, so the error does not average out but becomes a systematic bias in every total and mean. In the MFC multiphase flow simulation~\cite{wilfong26,Radhakrishnan_2024,Bryngelson_2021}, cuSZp3 at $\eo = 10^{-3}R$ shifts the volume fraction of 95.7\% of the cells by the same amount, moving the domain mean by $0.7\eo$, about 1,770 times the standard error of independent errors and nearly the whole margin that a worst-case QoI guarantee reserves. When the rising-bubble benchmark of Hysing et al.~\cite{risingbubble}, run with Basilisk~\cite{basilisk}, restarts eight times from checkpoints quantized with the cuSZp3 rule at $3.51\times10^{-4}R$, every save stores the liquid as 0.999987, which Basilisk treats as an interface, and the bubble rises 16\% slower than with uncompressed checkpoints. Every value meets the bound in both cases, and a bound less than 0.1\% smaller removes both effects.

\begin{figure}[t]
  \centering
  \includegraphics{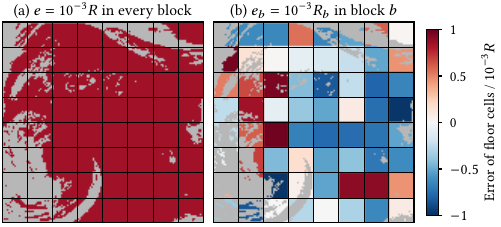}
  \caption{When blocks are compressed separately, the error of a repeated value changes from block to block. Both figures show Hurricane CLOUD (log10), compressed by cuSZp3 in $8\times8$ blocks. Cells at the floor of the log transform (88\%) are colored by their error divided by $10^{-3}R$, with $R$ the value range of the field; cloud cells are gray. (a) One bound $e = 10^{-3}R$ raises every floor cell by $0.84\times10^{-3}R$. (b) A relative bound resolved per block, as ADIOS2 does when it compresses each block on its own~\cite{adios2}: bounds $e_b = 10^{-3}R_b$ from block ranges $R_b$ between $0.89R$ and $R$ give errors from $-0.97\times10^{-3}R$ to $0.96\times10^{-3}R$; one constant block is stored exactly.}
  \label{fig:blocks}
  \Description{Two maps show the same cloud field. A single bound gives the background a uniform error. Local bounds produce blocks of positive and negative error.}
\end{figure}

Exploiting this structure in production faces three challenges. (1) The useful bounds lie less than 1\% below $\eo$ and depend on the data, so finding them by search costs many trial compressions per field. (2) The choice must keep every guarantee that users and tools rely on, so the bound cannot grow and the stream format and the decompressor cannot change. (3) It must fit parallel output. I/O libraries such as ADIOS2 hand the block of each rank or chunk to the compressor on its own~\cite{adios2}, and a relative bound is then resolved against the range of that block, because a global range would need a reduction across ranks. The error of a repeated value then changes from block to block (Figure~\ref{fig:blocks}).

We present \sysname{}, a meta-compressor that refines the error bound before compression. A small random sample captures the values and masses of repeated values and the histogram of floating-point exponents. From these statistics, \sysname{} selects a bound $e' \le \eo$, retaining $\eo$ when no gain is predicted. It requires no trial compression or changes to the compressor, format or decompressor. All guarantees derived for $\eo$ remain valid. Each rank decides independently to suppress subdomain-specific bias without communication. A single GPU kernel computes the sample statistics in parallel.

This paper makes the following contributions.
\begin{itemize}[leftmargin=*]
  \item We trace the fine-scale response of nine compressors, SZ3, SZ2, cuSZp3, FSZ, cuSZ, PFPL, ZFP, SPERR and MGARD-X, to five mechanisms, each with an exact or parameter-free model. The models predict the measured error closely, for example the MSE of fields with repeated values within 0.07\%.
  \item We design \sysname{}, which picks the bound from one small sample for compressors that round every value to the lattice $2e\mathbb{Z}$ and for SZ3 and PFPL at tight bounds. It decides independently and in parallel on each rank, without communication, and runs on the GPU as a single kernel that adds under 2\% to the compression kernel on full-size fields and under 0.25\% to an in situ compress-and-write pipeline at every field size.
  \item We evaluate \sysname{} on 51 fields of five SDRBench datasets (climate, hurricane, cosmology, weather and turbulence) and 14 fields of MFC, each at 12 bounds. On cuSZp3, FSZ and PFPL it moves the bound in 174 of these 780 cases and raises PSNR there by 8.4\,dB on average and by up to 26.2\,dB, while the cuSZp3 output stays within 0.1\% of its size in 171 of them. On the 25 fields with repeated values, the median bias of the domain mean drops from $0.16\eo$ to $0.005\eo$. At tight bounds, \sysname{} shrinks the output of SZ3 by up to 10.4\% and that of PFPL by up to 55\% at equal or higher PSNR.
  \item Across up to 30 restarts of three parallel scientific codes, MFC (multiphase flow), Athena++ (astrophysical gas dynamics) and Basilisk (interfacial flow), \sysname{} keeps the totals and benchmark quantities that each code reports 11 to 10,500 times closer to uncompressed runs than compression at $\eo$ does.
\end{itemize}

%% file: tex/02_Background.tex
\section{Background and Related Work}
\label{sec:background}

\subsection{Error-Bounded Lossy Compressors}
\label{sec:bg-compressors}

Error-bounded compressors for scientific data follow three designs. Prediction-based compressors predict each value from values that are already reconstructed and quantize the prediction error into bins of width $2e$~\cite{di2016fast, sz17, sz18}. SZ3 predicts with multilevel spline interpolation, stores a sparse grid of anchor points losslessly, and runs a sampling-based tuner that selects the interpolation type, the traversal direction and level-wise bounds before each compression~\cite{zhao2021optimizing, sz3}; QoZ~\cite{qoz}, HPEZ~\cite{HPEZ} and cuSZ-Hi~\cite{cusz-Hi} extend this tuning toward quality metrics and GPUs. Values whose reconstruction would leave the bound are stored verbatim. Prequantizing GPU compressors first round every value to the lattice $2e\mathbb{Z}$ and then encode differences of the integer codes. cuSZ predicts the integer codes with a Lorenzo predictor and Huffman-codes the residuals~\cite{tian2020cusz}. cuSZp3 stores the differences of each small block at a fixed bit width chosen per block~\cite{huang2023cuszp, cuSZp3}, FSZ adds a per-tile choice among Lorenzo predictors~\cite{FSZ}, and FZ-GPU~\cite{zhang2023fzgpu} and PFPL~\cite{PFPL} quantize the same way. Transform-based compressors encode coefficients. ZFP truncates bit planes of a block transform~\cite{zfp}, SPERR codes wavelet coefficients and corrects outliers~\cite{SPERR}, and MGARD-X refactors the data with a multilevel decomposition~\cite{ainsworth2018multilevel, Liang2022MGARD}.

Let $e$ denote an absolute error bound, $\eo$ the requested bound, and $e'$ the bound selected by \sysname{}. When no gain is predicted, $e'=\eo$. We denote the field range by $R$ and the relative bound by $e/R$.

\subsection{Structure of the Compression Error}
\label{sec:related}

Prior work explains the structure of quantization error or removes it inside the compressor, at the cost of a new format or decoder. A prequantizing compressor makes each reconstruction depend only on the value and the bound, so all copies of a repeated value share one error, and its resonance with the bound (Section~\ref{sec:m-res}) is predictable from a sample. Classical quantization theory describes when quantization error is uniform~\cite{Widrow,Sripad1977}, and image forensics detects requantization at a commensurate step~\cite{Hany2009}; resonance is their scientific-data form. Several works reshape this error inside the compressor. Jiao et al.\ reduce the banding of prequantization in smooth regions by an interpolation after decompression that lets the error exceed $e$ slightly~\cite{Jiao2026prequantization}. Quantizing $x - c$ for a stored offset $c$ would place one repeated value exactly on the lattice at any bound, SZ can store marked special values exactly and assign separate bounds to value ranges~\cite{liu2022tpds}, and Fox and Lindstrom analyze and correct the bias of the ZFP error~\cite{fox2024zfp,zfp}. The offset and the special values need a new stream format and decoder, and the ZFP correction is a rounding mode chosen when the library is built~\cite{zfp}. \sysname{} acts before compression, keeps the format and the decompressor, and never loosens the bound, so it combines with these methods, works on nearly repeated values as well, and shows where such format changes pay off.

\subsection{Preserving Quantities of Interest}
\label{sec:bg-qoi}

QoI-preserving methods impose strict requirements on error-bound refinement: they translate a tolerance on derived quantities into an error bound and guarantee that the tolerance holds even in the worst case. MGARD controls bounded linear quantities~\cite{mgard-qoi}, Jiao et al.\ derive pointwise bounds for differentiable quantities~\cite{Jiao2022}, QPET extends this to symbolic and multivariate quantities~\cite{qpet}, QProR retrieves data progressively under QoI error control~\cite{QProR}, and statistical methods predict the bias and uncertainty that compression adds to a quantity~\cite{TOPIQ}. \sysname{} runs inside the bound they return, so their guarantees hold, and removes the shared error that uses up most of their margin on fields with repeated values.

\subsection{Predicting and Tuning the Bound}
\label{sec:bg-tools}

Predictors estimate ratio and quality before a compression runs, and tuners search for the bound that meets a target. Lu et al.\ studied the ratio of SZ and ZFP across data and bounds~\cite{lu2018understanding}, Wang et al.\ extrapolate SZ and ZFP ratios from a base bound~\cite{2020WangTPDS}, zPerf models ratio and throughput from sampled features~\cite{zPerf}, Jin et al.\ estimate the Huffman bit rate and the quality of SZ3 from a 1\% sample with the MSE model $e^2/3$~\cite{jin2022improving}, DeepCQ trains a neural surrogate over $\log e$~\cite{DeepCQ}, and black-box prediction~\cite{robert2023blackbox} and SECRE~\cite{secre} estimate the ratio or the QoI error of a given bound. Tuners range from the fixed-PSNR formula of Tao et al., which inverts $e^2/3$~\cite{tao2018fixedpsnr}, and online selection between SZ and ZFP~\cite{tao2019optimizing} to global optimizers in FRaZ~\cite{FRaZ} and OptZConfig~\cite{OptZConfig}, ratio interpolation in FXRZ~\cite{FXRZ} and a language-model agent in LOCAA~\cite{LOCAA}.

These tools describe the error as noise bounded by $e$ and roughly independent from value to value, which partly cancels when a quantity sums many values, and they describe the response of the compressor as a smooth function of $\log e$. Several of them observed irregular responses: FRaZ a non-monotonic ratio for SZ2, OptZConfig a non-monotonic PSNR, and DeepCQ and LOCAA a staircase for ZFP. These works absorb them in the search or the surrogate. Section~\ref{sec:characterization} shows where it comes from: the representation changes with the bound. \sysname{} reads this structure from the same sample, replaces part of the search with one decision, and supplies terms to predictors (Section~\ref{sec:prediction}).

\subsection{Lossy Checkpointing}
\label{sec:bg-ckpt}

Lossy checkpointing lowers the cost of checkpoint and restart for iterative solvers~\cite{tao2018checkpoint} and PDE simulations, and its central problem is that compression errors can accumulate across restarts. For PDE simulations, the restart error stays below the discretization error when the tolerance follows the mesh and the order of the scheme~\cite{calhoun2019}. Gong et al.\ keep the kinetic and potential energy of second-order hyperbolic PDEs within tolerance through MGARD norms, so that errors do not grow across restarts~\cite{Gong2025}, and Fox et al.\ bound the extra iterations that inline ZFP compression costs iterative methods~\cite{fox2020stability}. These methods keep the accumulated error small in norms of the solution; \sysname{} removes a source of accumulation that they do not cover, the shift that a moving lattice adds to repeated values at every save (Section~\ref{sec:restart}), which decides conserved totals and exact values.

%% file: tex/03_Characterization.tex
\section{How the Error Bound Shapes the Compressed Representation}
\label{sec:characterization}

A compressor reads the bound in two ways. Smooth terms, such as the uniform-error MSE $e^2/3$ and the logarithmic growth of code lengths, shape the response across decades. Discrete choices select the representation: the compressor rounds $x/2e$ to an integer, rounds a reconstruction to the floating-point resolution of the data, compares sampled ratios, or takes the bit length of the largest code in a block. Each choice is a step or sawtooth function of $e$ with its own natural scale, and local irregularities of the response appear exactly where these functions jump. Table~\ref{tab:mechanisms} summarizes the five resulting mechanisms. The first two depend only on statistics that a small sample captures, and \sysname{} exploits them (Section~\ref{sec:design}). The other three account for the remaining irregularities and feed the predictors of Section~\ref{sec:prediction}.

\subsection{Methodology}
\label{sec:method}

\begin{table}[t]
  \caption{Compressors studied. All drivers call the official libraries; outputs match the official command-line tools byte for byte.}
  \label{tab:compressors}
  \small
  \begin{tabular}{@{}lll@{}}
    \toprule
    Compressor & Version & Design \\
    \midrule
    SZ3 & 3.4.1 (28387be) & Interpolation, sampling-based tuner \\
    SZ2 & 2.1.12.5 & Lorenzo and regression \\
    cuSZp3 & master (b5d880f) & Prequantization, fixed-length blocks \\
    FSZ & 1.0.1 (2cff93e) & Prequantization, adaptive Lorenzo \\
    cuSZ & 0.19.1 & Prequantization, Lorenzo, Huffman \\
    PFPL & main (36f5aae) & Prequantization, lossless outliers \\
    ZFP & 1.0.1 & Block transform, fixed accuracy \\
    SPERR & 0.8.5 & Wavelets, pointwise error mode \\
    MGARD-X & 1.6.0 & Multilevel, Huffman and Zstd \\
    \bottomrule
  \end{tabular}
\end{table}

Table~\ref{tab:compressors} lists the compressors. cuSZp3 runs in plain mode. Its outlier mode stores each block's leading value separately and gives identical reconstructions at every tested bound, with streams 3.5 times smaller on Hurricane CLOUD, so all accuracy results hold for both modes; Section~\ref{sec:gains} also reports outlier-mode sizes, and Figure~\ref{fig:window} uses the outlier mode. FSZ is the newest GPU design: it quantizes like cuSZp3, picks one of four Lorenzo variants for each tile of 256 values and packs blocks of 32 residuals at a fixed bit width~\cite{FSZ}. PFPL comes from the LC framework rather than the SZ family; it rounds to the same lattice and stores the few values whose reconstruction misses the bound verbatim~\cite{PFPL}. We run its CPU code, which writes the same streams as its GPU code. We call each compressor through its library in the configuration used by production I/O stacks. MGARD-X uses the Huffman and Zstd back end of its ADIOS2 integration, SPERR uses its pointwise error mode, and ZFP uses fixed-accuracy mode. The data come from SDRBench~\cite{Zhao_2020}: Hurricane ISABEL ($100\times500\times500$)~\cite{hurricane}, CESM-ATM ($1800\times3600$)~\cite{cesm-atm}, Nyx ($256^3$ crops)~\cite{nyx}, SCALE-LETKF ($98\times600\times600$ crops) and Miranda ($256\times384\times384$, float64)~\cite{Zhao_2020}, 51 fields in total. We also run the shock-bubble case of the MFC solver~\cite{wilfong26,Radhakrishnan_2024,Bryngelson_2021} at $2400\times800$ cells and keep seven float64 variables at two steps.

Coarse sweeps cover relative bounds from $2^{-20}$ to $2^{-3}$ with 32 bounds per octave for SZ3, cuSZp3, FSZ and cuSZ and 16 per octave for ZFP, SPERR, MGARD-X and float64 data. Dense sweeps place 101 to 401 bounds inside a 1\% window and 2,500 bounds over a factor of two. Every result is deterministic: 18 settings repeated five times give identical sizes and errors. Maximum errors come from independent decompression, and PSNR uses the full value range.

\begin{table*}[t]
  \caption{The five mechanisms by which the bound $e$ selects the representation, each varying on its own scale of $e$ with an exact or parameter-free model. M1 and M2 depend only on what a sample captures and drive the two rules of \sysname{}. $c$: repeated value; $u$: ulp (Section~\ref{sec:m-fp}).}
  \label{tab:mechanisms}
  \small
  \renewcommand{\arraystretch}{1.12}
  \begin{tabularx}{\textwidth}{@{}l>{\raggedright\arraybackslash}p{2.2cm}>{\raggedright\arraybackslash}X>{\raggedright\arraybackslash}p{2.0cm}>{\raggedright\arraybackslash}X>{\raggedright\arraybackslash}p{2.7cm}>{\raggedright\arraybackslash}p{2.5cm}@{}}
    \toprule
    & Mechanism & Compressors & Varies with & Model & Validation & Use in \sysname{} \\
    \midrule
    M1 & Resonance with repeated values & cuSZp3, FSZ, cuSZ, PFPL, SZ3 in Lorenzo mode & $1/(2e)$, frequency $|c|$ & Closed form, Eq.~\eqref{eq:atom} & MSE within 0.07\% & Resonance rule \\
    M2 & Floating-point sawtooth & SZ3 and PFPL on float32 data & $e/u$ for ulp $u$ & Eq.~\eqref{eq:ulp}, no fitted parameters; PFPL quantizer replica & Correlation 0.98 to 0.998; PFPL replica exact & Floating-point rule \\
    M3 & Configuration switches & SZ3 tuner, SZ2 bin count, MGARD-X raw storage & Thresholds & Replica of the decisions & 2,410/2,410 SZ3 outputs & Configuration reuse, predictors \\
    M4 & Bit-width staircase & cuSZp3, ZFP & $\log_2 e$ & Block bit widths & Sizes byte-exact & Size guard, predictors \\
    M5 & Coder noise & Zstd stage of SZ3 and MGARD-X & None & Statistical & 0.156\% size residual & Predictor accuracy floor \\
    \bottomrule
  \end{tabularx}
\end{table*}

\subsection{M1: Resonance with Repeated Values}
\label{sec:m-res}

Many scientific fields contain values that repeat exactly or almost exactly: the floor of a log-transformed concentration, a land fraction of 0 or 1, a fill value, or the pure-fluid value of a volume fraction. We call such a value a \emph{repeated value} $c$ and its share of the data its mass $p$. A prequantizing compressor maps every copy of a repeated value to $2e\round(c/2e)$, so all copies share the error $c - 2e\round(c/2e)$, which lies anywhere between 0 and $e$ depending on the phase of $c/2e$, its fractional part. With the remaining values spread uniformly within their bins, the MSE is
\begin{equation}
  D(e) = \sum_j p_j\bigl(c_j - 2e\round(c_j/2e)\bigr)^2 + \Bigl(1 - \sum_j p_j - p_z\Bigr)\frac{e^2}{3},
  \label{eq:atom}
\end{equation}
where $p_z$ is the share of exact zeros, which are always reconstructed exactly. The repeated-value term is periodic in $1/(2e)$ with frequency $|c_j|$ and vanishes at the \emph{resonant bounds} $e = |c|/(2n)$ for integer $n$; we call this periodic effect \emph{resonance}. The bounds that tuners, QoI frameworks and range-relative settings produce are arbitrary reals, so the phase of $c/2e$ is close to uniform in practice; an integer repeated value under a round absolute bound is the exception, as at the two end bounds of the Basilisk sweep in Section~\ref{sec:restart}. For a single repeated value, the ratio between the largest and the smallest MSE gives the swing
\begin{equation}
  \Delta_{\max} = 10\log_{10}\Bigl(1 + \frac{3p}{1-p}\Bigr)\ \text{dB}.
  \label{eq:swing}
\end{equation}
Neighboring resonant bounds lie a relative distance $2e/|c|$ apart, so a window of 1\% below $\eo$ contains one whenever $|c| \ge 200\,\eo$.

The same term sets the bias of the reconstruction. All copies of repeated value $j$ carry the same error, the \emph{shift} $\delta_j(e) = c_j - 2e\round(c_j/2e)$, so the mean error of the field is
\begin{equation}
  b(e) = \sum_j p_j\,\delta_j(e) + \beta_N, \qquad |\beta_N| \lesssim \frac{e}{\sqrt{3N}},
  \label{eq:bias}
\end{equation}
where $\beta_N$ collects the independent errors of the $N$ other values and shrinks with field size; we call $e/\sqrt{3N}$ the \emph{standard error}. The repeated-value part has the period of Equation~\eqref{eq:atom}, reaches $p_j e$ in magnitude and vanishes at resonant bounds. Any quantity summing or averaging the field inherits $b(e)$, and any test for the exact repeated value fails on all copies whenever $\delta_j \neq 0$. A resonant bound removes this systematic error, and the PSNR gain is its visible sign.

\textbf{How large a repeated value must be.} A repeated value matters for accumulated quantities when its contribution $p_j\delta_j$ to the mean exceeds the independent part, i.e., $p_j|\delta_j| > e/\sqrt{3N}$. At the worst phase this requires only $p > 1/\sqrt{3N}$, or 0.06\% for a million cells and 0.006\% for a hundred million, so a repeated value need not cover a large region. Of the 65 fields studied, 25 hold a repeated value above this threshold, at least $10^{-3}R$ from zero and ten times denser than its neighborhood: log-transformed fields, MFC fields, CESM fractions and Miranda density (the full list will accompany our artifact release). At the worst phase their repeated values can shift the mean by a median of 1,890 standard errors, and even repeated values of 1 to 6\% mass reach 79 to 533. Fourteen of the 25 repeat only nearly, with copies differing in the last digits. Nyx, raw SCALE-LETKF and most CESM fields hold none.

The cloud field in Figure~\ref{fig:window} has a repeated value $c = -12.84$ with mass $p = 0.884$. Equation~\eqref{eq:swing} predicts a swing of 13.8\,dB, which matches the measurement, and Equation~\eqref{eq:atom} stays within 0.07\% of the measured MSE at all 401 bounds. The size barely moves because only the phase of the repeated value changes and the code widths stay fixed. A periodogram over 2,500 bounds spanning a factor of two shows a single line at frequency 12.841 in $1/(2e)$ with normalized power 0.92; the 99th percentile of permuted data is 0.009, and the same test over $\log_2 e$, $\log_{10} e$ and $e$ finds no line above noise. Integer repeated values resonate at every $e = 1/(2n)$, including every power of two, so they look like a once-per-octave effect on logarithmic sweeps.

\textbf{Which compressors resonate.} Resonance needs the reconstruction of a constant region on the lattice $2e\mathbb{Z}$, and we call compressors with this property \emph{lattice quantizers}. Prequantizing compressors put every value on the lattice. A Lorenzo predictor puts the first value of a constant region there, because its prediction starts from zero, and every later value inherits that code, because the remaining residual is smaller than $e$. SZ3 in its Lorenzo mode therefore resonates exactly like cuSZp3: on the MFC volume fraction and pressure, the two give the same error on the repeated values at each of 101 bounds in a 1\% window, and on the cloud field of Figure~\ref{fig:window} the PSNR of SZ3 swings by 10.8\,dB. FSZ shares the quantization arithmetic of cuSZp3 and inherits the effect unchanged: in the coarse sweeps of 32 fields its PSNR rises with the bound between 1,317 pairs of adjacent bounds against 1,313 for cuSZp3, with the same largest rise of 13.1\,dB. PFPL spans 60.40 to 74.16\,dB on the cloud field within the window, the same range as cuSZp3, and FZ-GPU~\cite{zhang2023fzgpu} rounds to the same lattice before prediction. Interpolating compressors store the anchor points of a constant region losslessly and predict the rest from exact values, so the region reconstructs exactly. The PSNR of cuSZ swings by 13.76\,dB with its Lorenzo predictor and by 0.09\,dB with spline interpolation on the same field and window, and the default interpolation of SZ3 keeps the majority of the cells of repeated values exact. Transform-based compressors quantize coefficients rather than values; their repeated values still share an error, but it stays below 0.2\% of $e$ because their errors reach only a few percent of the bound.

\textbf{Nearly repeated values.} The values need not repeat exactly. In Miranda density, stored in float64, 72\% of the values lie within $5\times10^{-7}$ of 1 or 3, the densities of the two pure fluids. These nearly repeated values resonate as well: the MSE moves between 0.16 and 2.55 times $e^2/3$ from one bound to the next, while pressure from the same simulation follows a smooth curve (Figure~\ref{fig:f64}). Repeated values come from log-transformed concentrations, land and ocean fractions, fill values and phase indicators. In the MFC simulation, every phase indicator carries repeated values: 95.6\% of the volume fraction equals 1 within $1.5\times10^{-6}$, and pressure and velocity cluster at the ambient and post-shock states.

\subsection{M2: Floating-Point Rounding in SZ3 and PFPL}
\label{sec:m-fp}

\begin{figure}[t]
  \centering
  \begin{subfigure}[b]{0.9\linewidth}
    \includegraphics{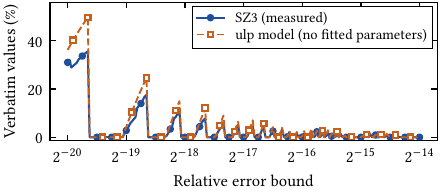}
    \caption{SZ3 verbatim values on CESM PSL}
    \label{fig:m4}
  \end{subfigure}\vfill
  \begin{subfigure}[b]{0.9\linewidth}
    \includegraphics{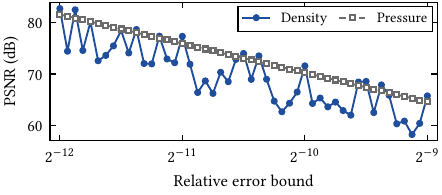}
    \caption{cuSZp3 PSNR on Miranda}
    \label{fig:f64}
  \end{subfigure}
  \caption{The two mechanisms that a sample predicts, within a factor of two in $e$. (a) M2: the share of values that SZ3 stores verbatim follows a parameter-free floating-point model. (b) Repeated values need not be exact: nearly repeated values in float64 Miranda density make the PSNR jump between neighboring bounds, while pressure, which has none, follows a smooth line.}
  \label{fig:m4f64}
  \Description{The share of verbatim values follows a sawtooth curve. The PSNR fluctuates for density but changes smoothly for pressure.}
\end{figure}

When $e$ spans only a few units in the last place (ulps) of the data, rounding the reconstruction to float32 can push it outside the bound, and SZ3 then stores the value verbatim. Group the values by binade, the range of magnitudes between two consecutive powers of two, such as $[1, 2)$ or $[2, 4)$, in which all floating-point numbers share one exponent and therefore one ulp $u_k$, and let $w_k$ be the share of values in binade $k$. The share of verbatim values is then
\begin{equation}
  P(e) = \sum_k w_k\,\frac{\max\bigl(0,\ \frc(e/u_k) - \tfrac{1}{2}\bigr)}{e/u_k},
  \label{eq:ulp}
\end{equation}
a sawtooth in $e$ with period $u_k$. It follows the measured share of verbatim values with correlation 0.998 on CESM PSL (Figure~\ref{fig:m4}), 0.992 on CESM TS and 0.997 and 0.982 on two SCALE-LETKF fields, and it overestimates the amplitude by about 1.3 times. The compressed size follows the sawtooth and swings from $+36\%$ to $-34\%$ around its trend across one tooth on PSL. For one binade of spacing $u$, the \emph{grid MSE} for $e = (m+f)u$ with integer $m$ and fraction $f$ is $D/u^2 = \bigl[\sum_{i<m}i^2 + m^2\min(1, f+\tfrac12)\bigr]/(m+f)$, which \sysname{} uses as an MSE condition in Section~\ref{sec:design-sz3}. The mechanism needs float32 data: on float64 Miranda fields the verbatim share stays at the share of anchor points, $1/32^3$. PFPL also rounds when it assigns a value to its bin: at tight bounds the float32 product of the value and $1/2e$ errs by about 1/64 of a bin and can pick the neighboring bin, which PFPL also stores verbatim. Its size swings more, between 3.35 and 7.86\,MB on CESM PSL across bounds 0.025 ulp apart.

\subsection{M3 to M5: Switches, Steps and Noise}
\label{sec:m-other}

\begin{figure*}[t]
  \centering
  \begin{subfigure}[b]{0.325\linewidth}
    \includegraphics{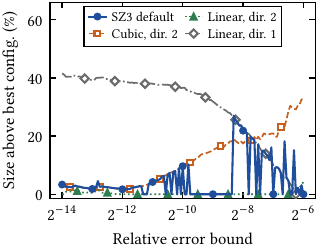}
    \caption{SZ3 default and fixed configurations}
    \label{fig:m1-sz3}
  \end{subfigure}\hfill
  \begin{subfigure}[b]{0.325\linewidth}
    \includegraphics{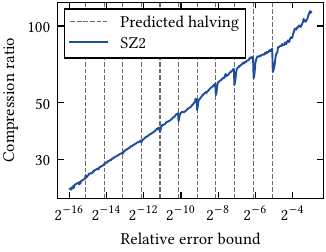}
    \caption{SZ2 compression ratio}
    \label{fig:m1-sz2}
  \end{subfigure}\hfill
  \begin{subfigure}[b]{0.325\linewidth}
    \includegraphics{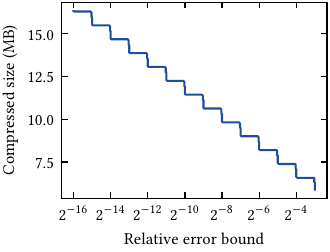}
    \caption{cuSZp3 size staircase}
    \label{fig:m3}
  \end{subfigure}
  \caption{Steps in compressed size that a sample cannot locate. (a) M3: on Hurricane P, the size of SZ3 jumps between the curves of fixed configurations whenever its tuner switches. (b) M3: on Hurricane QCLOUD (log10), every dip in the SZ2 compression ratio sits at a predicted halving of the quantization bin count. (c) M4: on CESM PSL, the cuSZp3 size drops once per doubling of the bound and stays constant in between.}
  \label{fig:m1m3}
  \Description{The first panel shows jumps between fixed configurations. The second shows dips near predicted bin-count changes. The third shows a staircase in compressed size.}
\end{figure*}

\textbf{M3: configuration switches.} SZ3 compresses a 0.5\% block sample with candidate configurations before each run and keeps the one with the highest sampled ratio; a new direction or bound scaling must beat the incumbent by 2\%. Our replica of the tuner selects the same configuration as SZ3 at all 2,410 tested bounds and produces byte-identical outputs. The response is smooth between switches and jumps at each switch (Figure~\ref{fig:m1-sz3}). The sampled ratio deviates from the full ratio by 2.5\% to 14\% RMS, more than the gap between the leading candidates, so the choice flips back and forth as $e$ changes. SZ2 rounds its quantization bin count up to a power of two, so the count halves once per octave and about 1\% of the values overflow right after each halving; a replica of this rule without fitted parameters predicts every spike on the field where FRaZ observed its irregular ratio curve (Figure~\ref{fig:m1-sz2}). MGARD-X stores raw data once its ratio would drop to about 1.

\textbf{M4: bit-width staircase.} cuSZp3 stores each block of code differences at the bit width of its largest entry and stores the first value of each block as an absolute code. On fields whose values lie far from zero relative to their range (a large offset), such as CESM PSL, most block widths drop by one bit exactly when $e$ doubles, so 545 bounds produce 68 distinct sizes and the PSNR rises by up to 5.3\,dB across a plateau of constant size (Figure~\ref{fig:m3}). Our model of the format reproduces these sizes byte for byte. FSZ codes Lorenzo differences of the codes, which removes the staircase but lets sizes move in both directions as the bound grows, and a bisection for the highest PSNR at no larger size, which assumes monotone sizes, captures 41\% of the PSNR gain that a dense search finds in a 5\% window (98\% on cuSZp3). ZFP applies the tolerance $2^{\lfloor\log_2 e\rfloor}$, so all bounds within an octave yield the same stream.

\textbf{M5: coder noise.} Within 31 segments of constant SZ3 configuration, the Huffman payload deviates from a smooth trend by 0.003\% RMS and the final Zstd output by 0.156\%. MGARD-X shows similar noise from its Zstd stage, and SPERR is monotone at our resolution. This noise sets the accuracy floor of any size predictor.

%% file: tex/04_Design.tex
\section{Choosing the Error Bound with \sysnameplain}
\label{sec:design}

\input{tex/fig_overview}

Given a field, a compressor and a requested bound $\eo$, \sysname{} seeks a bound $e' \in [(1-W)\eo,\eo]$, where $W$ is the relative window width. It aims to improve PSNR at nearly unchanged size or reduce size at equal or higher PSNR. As shown in Figure~\ref{fig:overview}, it selects the bound from a small random sample without trial compression. It leaves the compressor, stream format and decompressor unchanged. Since $e'\le\eo$, all guarantees derived for $\eo$ remain valid. We call a decision with $e'<\eo$ a \emph{move}.

\subsection{Mechanisms That a Sample Can Exploit}
\label{sec:design-scope}

\sysname{} acts on the mechanisms whose location in $e$ a sample determines. Resonance (M1) depends only on the values and masses of the repeated values, and the floating-point sawtooth (M2) depends only on the histogram of binades. A sample estimates both well, so \sysname{} turns them into the resonance rule for lattice quantizers and the floating-point rule for SZ3 and PFPL.

The other mechanisms enter \sysname{} in different ways. The SZ3 tuner switches (M3) follow from full-field ratios that the sampled ratios estimate with errors larger than the gaps between candidates (Section~\ref{sec:m-other}). \sysname{} therefore keeps the configuration that the tuner selects at $\eo$, reuses it at $\ep$, and uses the decision of the tuner as an input to predictors. The staircase of cuSZp3 (M4) offers a PSNR gain of up to 5.3\,dB at constant size across a plateau. Its edges depend on the largest code in every block, which a sparse sample does not observe, so locating them takes a pass over the full field. ZFP returns identical streams within an octave, which leaves nothing to select, and coder noise (M5) offers no structure.

\subsection{Resonance Rule for Lattice Quantizers}
\label{sec:design-snap}

\begin{algorithm}[t]
  \caption{Resonance rule for lattice quantizers, run by each rank on its own block. On the GPU, lines 1 to 3 form one kernel and the host runs the rest.}
  \label{alg:snap}
  \small
  \KwIn{field $x$, bound $\eo$, window $W$, gain threshold $\tau$}
  \KwOut{bound $\ep \in [(1-W)\eo, \eo]$}
  $S \leftarrow$ random sample of $x$ (1\% on CPU, 2,048 values on GPU)\;
  $p_z \leftarrow$ share of exact zeros in $S$\;
  Group the other values by $\round(s / 0.05\eo)$; keep groups with $\ge 1\%$ of $S$ as clusters $(c_j, p_j, \sigma_j^2)$\;
  $u \leftarrow$ spacing of the compressor arithmetic at $\max_{s \in S}|s|$\;
  $\mathcal{E} \leftarrow \{\eo\} \cup \{|c_j|/(2n) : n \in \mathbb{N}\} \cap [(1-W)\eo, \eo - 2u]$\;
  \ForEach{$e \in \mathcal{E}$}{
    $\hat D(e) \leftarrow$ Eq.~\ref{eq:atom} with $\delta_j^2+\sigma_j^2$ in place of $\delta_j^2$ and the compressor arithmetic at $e$\;
    \lIf{a cluster changes $\mathrm{bitlen}(\round(c_j/2e))$}{discard $e$}
  }
  $\ep \leftarrow \max\{e \in \mathcal{E} : \hat D(e) \le 10^{0.01} \min_{\mathcal{E}} \hat D\}$\;
  \lIf{$10\log_{10}(\hat D(\eo)/\hat D(\ep)) \ge \tau$}{\Return $\ep$}
  \Return $\eo$\;
\end{algorithm}

Algorithm~\ref{alg:snap} finds the bound in the window that minimizes the predicted distortion of the sample. Its repeated-value part $\sum_j p_j\delta_j^2$ bounds the repeated-value part of the bias in Equation~\eqref{eq:bias}: by the Cauchy--Schwarz inequality, $\big(\sum_j p_j\delta_j\big)^2 \le \big(\sum_j p_j\big)\sum_j p_j\delta_j^2$. Driving this term down therefore shrinks the bias and the error of every single repeated value together, and exact-value tests need the latter. Exact zeros form a class of their own, because every prequantizing compressor reconstructs them exactly. The other sampled values form clusters of width $0.05\eo$, and clusters that hold at least 1\% of the sample are kept. Exact repeats form clusters of zero width; nearly repeated values such as the pure-fluid densities of Miranda form narrow ones. Each cluster center $c_j$ contributes its resonant bounds $|c_j|/(2n)$ inside the window as candidates. \sysname{} scores every candidate with Equation~\eqref{eq:atom}, using the spread $\sigma_j^2$ of each cluster and the reconstruction of each center under the floating-point operations of the compressor: the float32 reciprocal and rounding steps that cuSZp3 and FSZ share, the float32 conversion of the bound in the float64 interface of cuSZp3, and the round-half-even step in the float64 path of FSZ. Several resonant bounds often predict almost the same distortion. \sysname{} takes the largest bound within 0.1\,dB of the best, which keeps $\ep$ as close to $\eo$ as the gain allows.

Two checks, a size guard and a margin, keep the size and the bound in place. Section~\ref{sec:m-other} shows that cuSZp3 sizes depend on the bit widths of the integer codes, and the codes of a cluster have bit length $\mathrm{bitlen}(\round(c/2e))$; \sysname{} rejects candidates that change this bit length for any cluster. Floating-point rounding lets a compressor exceed its bound by about one spacing $u$ of its arithmetic at the largest magnitude, and the output at $\eo$ shows the same overshoot. Candidates therefore stay at least $2u$ below $\eo$, with $u$ taken at the largest sampled magnitude or, for range-relative bounds, at the largest magnitude of the field. Across all evaluated moves, this margin keeps the maximum error of every output within $\eo$ (Section~\ref{sec:gains}). The rule moves the bound only when the predicted gain reaches $\tau = 0.5$\,dB, and we use $W = 1\%$. A resonant bound falls within this window whenever $|c| \ge 200\eo$, which covers log floors, fill values and pure fluids at practical bounds.

\textbf{Sample size.} The rule needs the centers and masses of the heavy clusters. Repeated values below the 1\% detection threshold cannot reach the gain threshold: by Equation~\eqref{eq:swing}, a mass of $p = 0.01$ limits the swing to 0.13\,dB, below $\tau$. For a cluster above the threshold, Hoeffding's inequality bounds the error of its estimated mass by 0.03 with 95\% probability for a sample of 2,048 values, independently of the field size, and the center of an exact repeat is exact in any sample. The CPU path uses the 1\% sample that sampling-based predictors already draw, and the GPU path 2,048 values for a constant decision time, with the same gains (Section~\ref{sec:accuracy}).

\subsection{Floating-Point Rule for SZ3 and PFPL}
\label{sec:design-sz3}

At tight bounds on fields with a large offset, Section~\ref{sec:m-fp} shows that the size of SZ3 follows the floating-point sawtooth of Equation~\eqref{eq:ulp}. A binade is a range of magnitudes between two consecutive powers of two, such as $[1, 2)$, in which all floating-point numbers share one exponent and hence one spacing $u_k$. \sysname{} estimates the share $w_k$ of values in each binade from the sample and evaluates $P(e)$ on 400 evenly spaced bounds in $[0.9\eo, \eo]$ ($W = 10\%$) and, for each binade with $w_k > 1\%$, on $(\lfloor \eo/u_k - \tfrac12 \rfloor + \tfrac12)\,u_k$, the top of the nearest half period below $\eo$ in which that binade has no verbatim values. Among the bounds whose grid MSE is at least 1\% below the MSE at $\eo$, it picks the one with the fewest predicted verbatim values, the largest on a tie, and moves only if the predicted share drops by at least 0.2 percentage points. Verbatim values are exact, so removing them lowers the size and can raise the MSE; the grid MSE model of Section~\ref{sec:m-fp} captures this trade. SZ3 then runs at $\ep$ with the configuration that the SZ3 tuner selected at $\eo$, which the public SZ3 interface accepts directly. Reusing the configuration matters because a tuner switch at $\ep$ would change the response by more than the gain. If SZ3 tunes again at $\ep$, only 52\% of moves improve both size and PSNR; with the configuration reused, all do. For PFPL the rule replays a float32 replica of the PFPL quantizer on the sample in place of Equation~\eqref{eq:ulp}, which misses the rounding of the bin assignment, with the same candidates and thresholds. It runs only when the resonance rule keeps $\eo$; on the bounds that both evaluations share, no baseline is moved by both rules.

\subsection{GPU Implementation}
\label{sec:design-gpu}

In situ GPU pipelines keep the field in device memory, so the decision runs on the device as a single kernel that writes its result straight into pinned host memory. Thirty-two thread blocks share the loads of the 2,048 values, which hides their memory latency, and each value comes from its own stride segment at a random offset, which keeps the sample free of aliasing with periodic data. Each value becomes a 32-bit cluster key and a single-precision offset from the center of its key. The last block to finish orders the pairs with a stable radix sort of 8-bit digits in shared memory, and one segmented scan over the sorted pairs forms the count, the sum and the sum of squares of each run of equal keys, so no two threads contend for a counter even when most of the sample falls into one cluster. Single precision keeps this pass fast on workstation GPUs, whose double-precision throughput is low. Each run that holds at least 1\% of the sample, zeros excluded, yields the count, mean and variance of a cluster, at most 64 clusters. The host scores the resonant candidates with a replica of the arithmetic of the target compressor and launches the compressor once with the chosen bound. A launch and synchronization alone take about 5\,\textmu s, and the full decision takes 0.012 to 0.014\,ms regardless of the field size.

%% file: tex/fig_overview.tex
\begin{figure*}[t]
  \centering
  \begin{tikzpicture}[
      font=\footnotesize,
      line width=0.6pt,
      >={Stealth[length=4pt,width=3.2pt]},
      box/.style={draw=black, rounded corners=1.5pt, fill=white, inner sep=3pt, minimum height=9mm, align=center},
      abe/.style={box, fill=black!7},
      arr/.style={->, draw=black},
      lab/.style={fill=white, inner sep=1pt},
    ]
    \node[box, text width=1.75cm] (in) at (0, 0) {Field $x$,\\requested\\bound $e_0$};
    \node[abe, text width=1.85cm] (smp) at (2.55, 0) {Small random sample of $x$};
    \node[abe, text width=2.85cm, align=left] (mod) at (5.65, 0)
      {\textbf{Mechanism models}\\M1 repeated values $(c_j, p_j)$\\M2 binade masses $w_k$\\M3 tuner configuration\\M4 code bit widths};
    \node[abe, text width=2.9cm] (sel) at (9.35, 0.95)
      {\textbf{Bound selection}\\score candidates $e' \le e_0$,\\size guard, gain $\ge \tau$};
    \node[abe, text width=2.9cm] (trm) at (9.35, -0.95)
      {\textbf{Model terms}\\for predictors};
    \node[box, text width=2.05cm] (cmp) at (12.75, 0.95) {Unchanged\\compressor at $e'$};
    \node[box, text width=1.95cm] (out) at (15.45, 0.95) {Standard stream,\\error $\le e_0$};
    \node[box, text width=2.05cm] (prd) at (12.75, -0.95) {Ratio and PSNR\\predictors};
    \begin{scope}[on background layer]
      \node[draw=black!55, dashed, rounded corners=2pt, inner xsep=5pt, inner ysep=6pt, fit=(smp) (mod) (sel) (trm)] (frame) {};
    \end{scope}
    \node[anchor=south west, inner sep=1pt] at ($(frame.north west) + (4pt, 1pt)$) {\sysname{} on each rank (no trial compression, no communication)};
    \draw[arr] (in) -- (smp);
    \draw[arr] (smp) -- (mod);
    \draw[arr] (mod.east) ++(0, 0.3) -| ($(sel.west) + (-0.3, 0)$) -- (sel.west);
    \draw[arr] (mod.east) ++(0, -0.3) -| ($(trm.west) + (-0.3, 0)$) -- (trm.west);
    \draw[arr] (sel) -- node[lab, above, pos=0.72] {$e'$} (cmp);
    \draw[arr] (cmp) -- (out);
    \draw[arr] (trm) -- (prd);
    \draw[arr] (in.north) |- ($(frame.north) + (0, 0.55)$) -| node[lab, pos=0.25, above] {$x$} (cmp.north);
  \end{tikzpicture}
  \caption{Overview of \sysname{}. Each rank runs it on its own block, with no communication between ranks. A small sample of the block (1\% on the CPU, 2,048 values on the GPU, where sampling and cluster statistics form one kernel) feeds models of the mechanisms. Bound selection passes a bound $e' \le e_0$ to the unchanged compressor, or $e_0$ itself when the predicted PSNR gain is below $\tau$. The same models give predictors per-mechanism input terms (Section~\ref{sec:prediction}).}
  \label{fig:overview}
  \Description{A sample of the field supplies statistics for the models. One branch selects a bound for the compressor, and the other supplies inputs to ratio and quality predictors.}
\end{figure*}
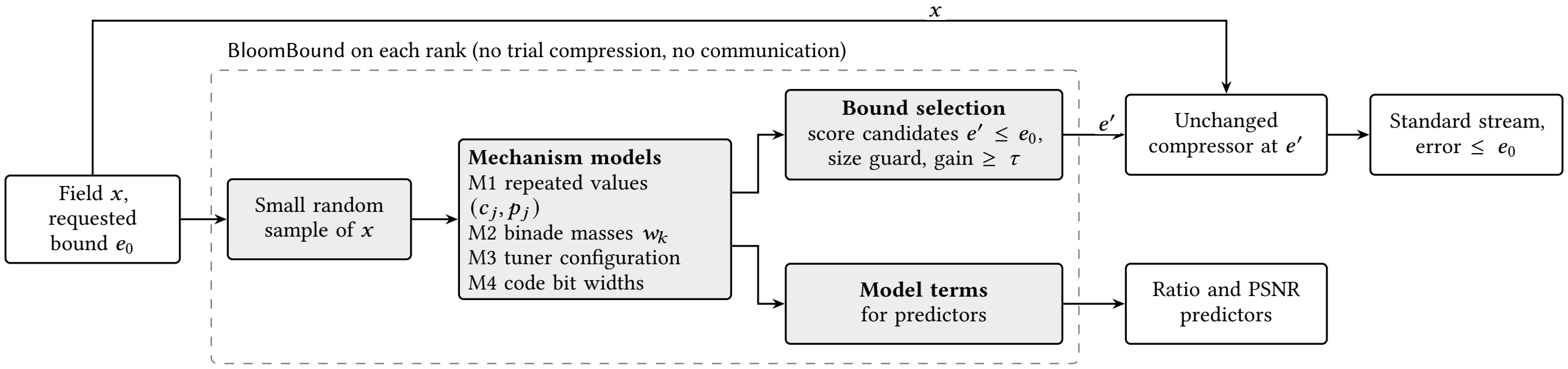

%% file: tex/05_Experiment.tex
\section{Evaluation}
\label{sec:evaluation}

\subsection{Setup}
\label{sec:setup}

We run GPU compressors on an NVIDIA RTX PRO 6000 Blackwell Max-Q GPU with 96\,GB of memory, CUDA 13.1 and driver 580, and CPU compressors, including PFPL, on an AMD Ryzen Threadripper PRO 9955WX with 16 cores and 512\,GB of memory, with GCC 13.3 on Ubuntu 24.04. Data and sweeps follow Section~\ref{sec:method}. The resonance rule was developed on four fields (Hurricane CLOUD and QRAIN in log10 form, CESM LANDFRAC and OCNFRAC). We apply it unchanged to all 51 SDRBench fields and the 14 MFC fields, each at 12 bounds spaced evenly in $\log e$, from $10^{-5}R$ to $10^{-2}R$ for float32 data and from $10^{-6}R$ to $10^{-2}R$ for float64 data. This gives 780 baselines, pairs of field and bound, per compressor, and the other 47 SDRBench fields are held out. A move is a baseline at which \sysname{} lowers the bound, that is, returns $\ep < \eo$. The decision for PFPL uses the float32 arithmetic model of cuSZp3 and a double-precision bound for float64 data. We report PSNR against the full value range, the size with all metadata, and the maximum error from independent decompression. ZFP, SPERR and MGARD-X offer no choice inside a 1\% window (Section~\ref{sec:m-other}), and the rules leave them at $\eo$.

\subsection{Gains in PSNR and Size}
\label{sec:gains}

\begin{table}[t]
  \caption{The resonance rule on three lattice quantizers over the same 780 baselines. Size changes are relative to the stream at $\eo$; column $\le 0$ counts moves that keep or shrink the size.}
  \label{tab:codecs}
  \small
  \setlength{\tabcolsep}{3pt}
  \begin{tabular}{@{}lrrrrr@{}}
    \toprule
    & & \multicolumn{2}{c}{PSNR gain} & \multicolumn{2}{c@{}}{Size change} \\
    \cmidrule(lr){3-4}\cmidrule(l){5-6}
    Compressor & Moves & Mean & Min & Median & $\le 0$ \\
    \midrule
    cuSZp3 & 174 & 8.41\,dB & 0.61\,dB & $+0.0005\%$ & 71 \\
    FSZ & 174 & 8.41\,dB & 0.62\,dB & $+0.002\%$ & 86 \\
    PFPL & 174 & 8.41\,dB & 0.62\,dB & $-0.15\%$ & 123 \\
    \bottomrule
  \end{tabular}
\end{table}

\begin{figure}[t]
  \centering
  \includegraphics{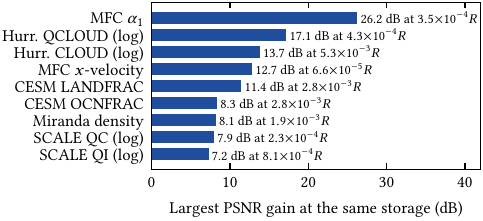}
  \caption{The resonance rule (M1) raises the PSNR at the same storage on 16 variables with repeated values; shown are the two variables with the largest gains in each dataset. Each bar gives the largest gain of a variable on cuSZp3 and the bound where it occurs; FSZ gains the same PSNR. Over all 174 moves the cuSZp3 output grows by at most 0.14\% and FSZ changes by $-3.2\%$ to $+0.74\%$. $\alpha_1$: volume fraction of fluid 1.}
  \label{fig:gains}
  \Description{Horizontal bars compare the largest PSNR gains on eight variables. The MFC volume fraction shows the largest gain.}
\end{figure}

Table~\ref{tab:codecs} compares the three lattice quantizers. The rule makes the same 174 moves on all of them, because they place every value on the same lattice. Every output keeps its maximum error within $\eo$; at the same 174 bounds, cuSZp3 and FSZ at $\eo$ exceed $\eo$ by rounding 51 times, by at most 0.2\%. On cuSZp3 the size stays within 0.1\% of the output at $\eo$ in 171 moves; in its outlier mode, whose streams are five times smaller on these fields, the same moves change the size by at most 0.72\%. FSZ writes streams about half as large, and its sizes move in both directions. The 19 PFPL moves that add more than 1\% are float64 MFC fields with streams of 50 to 300\,KB at ratios above 100, which gain 1.9 to 20\,dB. cuSZ shares the reconstruction of cuSZp3 and gains the same PSNR. On full-size fields, Nyx at $512^3$, SCALE-LETKF at $98\times1200\times1200$ and the checkpoints of Section~\ref{sec:restart}, cuSZp3 and FSZ make 99 moves over 348 baselines each, none on fields whose repeated values already lie on the lattice, with a median gain of 8.6\,dB, median size changes within 0.02\% and every output within $\eo$.

A black-box search reaches these gains only through many trials: the best of $K$ trial compressions at random or evenly spaced bounds in the same window captures a median 73\% of the gain of \sysname{} with 4 trials and 97 to 98\% with 16, while \sysname{} needs none.

Figure~\ref{fig:gains} shows the largest gains, two variables per dataset. Of the 174 moves, 111 come from MFC, 39 from log fields, 14 from CESM fractions and 10 from Miranda. The gains reach 17.1\,dB on held-out SDRBench data and 26.2\,dB on the MFC volume fraction, a 99.8\% lower MSE at the same storage. At the bounds that applications use most, $10^{-4}R$ to $10^{-3}R$, the rule moves 64\% of the baselines with repeated values, by a median of 8.3\,dB. Above $10^{-3}R$ fewer move, because a resonant bound lies in the window only when $|c| \ge 200\eo$. Over all 300 baselines of the 25 fields with repeated values, including those that the rule leaves at $\eo$, the median PSNR gain is 2.8\,dB and the median bias of the domain mean drops from $0.16\eo$ to $0.005\eo$ (551 to 21 standard errors).

\begin{figure}[t]
  \centering
  \includegraphics{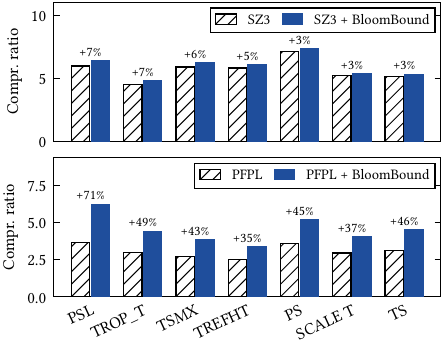}
  \caption{The floating-point rule (M2) shrinks the outputs of SZ3 and PFPL at tight bounds. Compression ratio of (a) SZ3 and (b) PFPL at the requested bound and with the rule, on six CESM fields and SCALE T, over all bounds that the rule moves on each field. Labels give the ratio gain; the PSNR is equal or higher in every move.}
  \label{fig:ulp-moves}
  \Description{Paired bars show higher compression ratios with the floating-point rule for both SZ3 and PFPL on the seven fields shown.}
\end{figure}

The floating-point rule works on SZ3 at tight bounds, from $3\times10^{-7}R$ to $6\times10^{-5}R$ on seven fields with large offsets. Figure~\ref{fig:ulp-moves} shows the compression ratio per field. All 29 moves shrink the output, by 0.5\% to 10.4\% (2.6\% to 6.1\% on average per field), and raise the PSNR by 0.03 to 0.54\,dB. Two moves compress losslessly at both bounds and therefore keep the same zero error. The largest compression ratio gains are 11.6\% on CESM PSL and 10.8\% on CESM TREFHT. The median share of verbatim values falls from 0.97\% to 0.06\%. On PFPL, over 1,056 baselines of 44 float32 fields at tight and moderate bounds, the rule moves the bound at one in six of them, on 36 fields, and every move shrinks the output, by a median of 19\% and by up to 55\%, at equal or higher PSNR and with every error within $\eo$.

\subsection{How Well the Sample Predicts the Gain}
\label{sec:accuracy}

\sysname{} relies on accurate predictions of the PSNR gain from samples. Over all 174 moves on cuSZp3, the prediction misses the measured gain by 0.09\,dB on average on SDRBench data (Pearson correlation 0.9992) and by 0.43\,dB on the MFC fields (0.998), with a maximum error of 1.4\,dB. FSZ and PFPL quantize with the same arithmetic and match these figures. The prediction holds on held-out fields and on float64 nearly repeated values without any change to the rule. On fields without repeated values, such as Miranda pressure and Nyx, the rule keeps $\eo$. No move lowers the PSNR.

The GPU path draws 2,048 values, one per stride segment at a random offset. We repeat every decision with 20 random samples of 512 to 65,536 values. With 2,048 values, the rule makes the same choice to move or to keep $\eo$ as with the 1\% sample in 99.87\% of the cases and keeps all of the measured gain. Even 512 values keep 99.98\% of the gain (Section~\ref{sec:design-snap}).

\subsection{Cost}
\label{sec:cost}

\begin{figure}[t]
  \centering
  \includegraphics{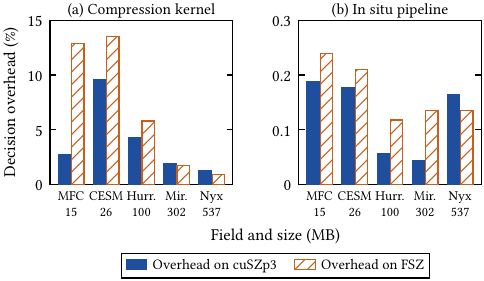}
  \caption{The decision is a fixed cost, so its overhead follows the compression time and stays below 0.25\% of the in situ pipeline at every field size. Time of the full \sysname{} decision at every call relative to (a) the compression kernel of cuSZp3 and FSZ and (b) the in situ pipeline that also copies the stream to the host and writes it to storage, on five fields in device memory (Hurr.: Hurricane, Mir.: Miranda; median of 20 runs at each of four bounds).}
  \label{fig:gpu}
  \Description{Grouped bars compare the cost of selecting a bound with the time spent in the compression kernel and in the full pipeline. The relative cost is smaller for the full pipeline.}
\end{figure}

Figure~\ref{fig:gpu} shows the overhead of the GPU decision on five fields of 15 to 537\,MB, already in device memory. The decision takes 0.012--0.014\,ms, including about 5\,$\mu$s for launch and synchronization, independent of field size. It adds 0.9--1.9\% to compression time on full-size Miranda and Nyx fields and 2.7--13.5\% on fields of 15--100\,MB, whose compression kernels take 0.1--0.5\,ms. The overhead stays below 0.25\% in an in situ pipeline that includes device-to-host transfer and storage.

\subsection{The Models in Predictors and QoI Searches}
\label{sec:prediction}
\label{sec:tuning}

Predictors treat $e$ as a continuous input and have to learn every step of the response. Each mechanism instead names the representation that a bound selects, and the same 1\% sample computes it at no cost: the exact sample distortion with the errors of the repeated values (M1) for lattice quantizers, a replica of the SZ3 tuner for SZ3 and the tolerance $2^{\lfloor\log_2 e\rfloor}$ for ZFP. We reimplement three published predictors~\cite{tao2018fixedpsnr, jin2022improving, 2020WangTPDS} and a DeepCQ-style network and let them predict through these representations. Their worst-field 99th percentile PSNR error stays within 1.3\,dB, where even the best smooth fit to the measured response misses by 8.2 and 9.8\,dB on cuSZp3 and cuSZ. The improvement does not depend on repeated values: on the 40 fields without them, the median PSNR error of the uniform-error model for cuSZp3 drops from 0.21 to 0.015\,dB, and for SZ3 that of the best smooth fit from 0.35 to 0.019\,dB.

\sysname{} also strengthens searches for the loosest bound that meets a QoI tolerance, because it lowers the error at every bound that such a search tests. A search that walks eight bounds per octave from $2^{-3}R$ to $2^{-20}R$ and accepts the loosest bound whose worst regional mean error stays within $10^{-4}R$ or $10^{-5}R$ finds, with \sysname{} refining each bound, bounds up to 53 times looser on eleven fields with repeated values, and the cuSZp3 output shrinks by a median factor of 1.3 and by up to 1.8, with no field worse.

\subsection{Preserving Downstream Quantities}
\label{sec:qoi}

\begin{table}[t]
  \caption{Downstream quantities at the requested bound $\eo$ and at the bound $\ep$ chosen by \sysname{}, as medians over the moves. Both compressors give the same values at $\eo$. A cell is off its repeated value when its reconstruction leaves the value by more than the natural spread of the value (three standard deviations, at least $10^{-6}R$); tests for that value, such as LANDFRAC $=1$ for land, then fail on the cell. The cloud cover of a log field is the share of cells above its floor. $\alpha_1$: volume fraction of fluid 1; $\alpha_1\rho_1$: partial density of fluid 1.}
  \label{tab:qoi}
  \small
  \setlength{\tabcolsep}{2.6pt}
  \begin{tabularx}{\linewidth}{@{}Xrrrr@{}}
    \toprule
    Quantity & Moves & At $\eo$ & \multicolumn{2}{c@{}}{At $\ep$} \\
    \cmidrule(l){4-5}
     & & & cuSZp3 & FSZ \\
    \midrule
    \multicolumn{5}{@{}l}{\emph{Linear quantities}} \\
    $|$Mean error$|$ / $\eo$ & 174 & 0.34 & 0.0013 & 0.0005 \\
    $|$Mean error$|$ / standard error & 174 & 1{,}130 & 5.7 & 3.8 \\
    MFC $\alpha_1$ domain mean, rel.\ error & 24 & $6.2{\times}10^{-5}$ & $2.0{\times}10^{-8}$ & $1.7{\times}10^{-9}$ \\
    MFC $\alpha_1\rho_1$ total mass, rel.\ error & 21 & $2.7{\times}10^{-5}$ & $8.5{\times}10^{-7}$ & $8.7{\times}10^{-7}$ \\
    MFC mean pressure, rel.\ error & 24 & $7.1{\times}10^{-5}$ & $6.3{\times}10^{-7}$ & $6.5{\times}10^{-7}$ \\
    CESM land area, rel.\ error & 7 & $1.6{\times}10^{-4}$ & $2.8{\times}10^{-8}$ & $2.8{\times}10^{-8}$ \\
    \multicolumn{5}{@{}l}{\emph{Non-linear quantities: exact-value and threshold tests}} \\
    Cells off their repeated value & 174 & 96.5\% & 0\% & 0\% \\
    CESM land cells changed & 7 & 100\% & 0\% & 4.0\% \\
    Miranda pure-fluid cells changed & 10 & 100\% & 0\% & 0\% \\
    Cloud cover of log fields, rel.\ error & 39 & 157\% & $1.6{\times}10^{-7}$ & $1.6{\times}10^{-7}$ \\
    \bottomrule
  \end{tabularx}
\end{table}

\begin{figure*}[t]
  \centering
  \includegraphics{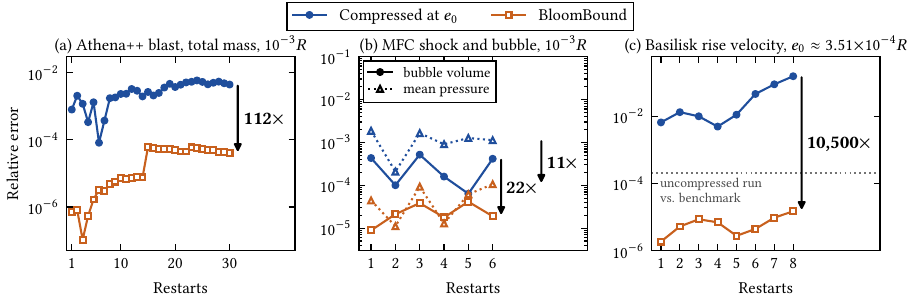}
  \caption{Error accumulated over restarts, each from a freshly compressed checkpoint, relative to uncompressed restarts; $\eo$ is relative to the range of each checkpoint. Bold numbers give how many times smaller the error with \sysname{} is after the last restart. (a) Athena++ total mass, 30 restarts at $10^{-3}R$. (b) MFC bubble volume and mean pressure, six restarts at $10^{-3}R$. (c) Basilisk rise velocity, eight restarts at $\eo \approx 3.51\times10^{-4}R$. For this run we used the eighth of 12 logarithmically spaced bounds from $10^{-6}R$ to $10^{-2}R$. Restarts are evenly spaced (Section~\ref{sec:restart}).}
  \label{fig:restart}
  \Description{Lines track relative errors over successive restarts in three simulations. The largest final separation occurs in the rise velocity of the Basilisk bubble.}
\end{figure*}

\sysname{} lowers the error of both linear and non-linear quantities of interest. Repeated values share one error, so the change of representation shows first in quantities that sum the field and in quantities that test for exact values or thresholds, and Table~\ref{tab:qoi} measures both kinds on every move. Across the 174 moves, the error of the domain mean drops from a median of $0.34\eo$, about 1,130 times the standard error that independent errors would leave, to $0.0013\eo$ on cuSZp3 and $0.0005\eo$ on FSZ, and it shrinks in 173 moves. The median share of repeated-value cells that leave their value drops from 96.5\% to zero. For the example of Section~\ref{sec:introduction}, the MFC volume fraction at $\eo = 10^{-3}R$, the measured bias of the domain mean falls from 1,770 standard errors to 0.18.

Domain means and totals of the MFC fields and the land area of CESM become 30 to 5,700 times more accurate under the same requested bound. Exact-value and threshold tests recover as well. The cover of log fields is off by a median 157\% at $\eo$, because the raised floor counts as cloud, and within $2\times10^{-7}$ after the move. At $\eo$ the median move changes every land-only cell of CESM LANDFRAC, and after the move cuSZp3 restores them exactly at the median and within $10^{-6}$ in all moves; FSZ changes the last bit of 4\% of them through a floating-point tile mean. The other values keep their accuracy: on SDRBench data, the RMSE outside the clusters of repeated values changes by a median factor of 0.998.

Regional statistics inherit the shift in full. Over latitude bands and boxes for CESM and equal blocks elsewhere, the median regional mean is off by 0.035 to $0.48\eo$ at $\eo$, and 45\% to 98\% of the regions exceed $0.1\eo$; after the move the median error is below $0.002\eo$ on every dataset, and at most 0.4\% of the regions exceed $0.1\eo$.

QoI-preserving compressors reach such quantities by design: MGARD bounds bounded linear functionals through their operator norm~\cite{mgard-qoi,gong2021}, and later work extends such guarantees to differentiable, symbolic and multivariate quantities, learned compressors, progressive retrieval and the stability of PDE solvers~\cite{Jiao2022, qpet, Lee2022, QProR, Gong2025, safeguard}. \sysname{} fills a gap in the general-purpose compressors deployed today: it lowers their error at no cost in size with every guarantee of $\eo$ intact, and the QoI errors drop with it.

\textbf{Bounds per subdomain.} Parallel I/O libraries often compress the subdomain of each rank or each chunk on its own~\cite{adios2, hdf5-filter}, and a relative bound then follows the range of each part. We split each field into 64 subdomains and derive the bound of each from its range, storing constant ones exactly. The shift of a repeated value then varies between $-0.97\eo$ and $+0.96\eo$ across the subdomains of Hurricane CLOUD and Miranda density, so the bias follows the domain decomposition (Figure~\ref{fig:blocks}b). Deciding per subdomain keeps the shifts within $0.16\eo$ and the bias within 19 standard errors.

\textbf{Where bias remains.} After the rule, 11\% of the 300 baselines above keep a bias of the domain mean above $0.05\eo$ (58\% at $\eo$), mostly log fields with several floors.

\subsection{Restarted Simulations}
\label{sec:restart}

Restarting from a compressed checkpoint carries the shift into the physics.We restart three codes from states reconstructed by cuSZp3 and judge each run only by quantities that the code itself reports or that its benchmark defines: the total mass and energy that Athena++ logs to check conservation~\cite{stone2020athena++}, the bubble volume, fluid mass and mean pressure that shock and bubble studies with MFC track~\cite{Haas_Sturtevant_1987}, and the rise velocity and centroid that the rising-bubble benchmark compares across codes~\cite{risingbubble}. MFC restarts its shock and bubble case at step 1,800 and runs 900 steps. Athena++ restarts its blast wave on $256^3$ cells at $t = 0.15$ and runs to $t = 0.4$. Basilisk~\cite{basilisk} restarts its rising bubble, case~1 of the benchmark, at $t = 1$ on $1024\times256$ cells and runs to $t = 3$. \sysname{} lowers the bound only for variables with repeated values, by less than 1\%, and all runs stay stable.

Conservative schemes keep the shift for the whole run. Athena++ writes the total mass and energy of every step to its history file, and each run keeps them constant. At $\eo$ the history shows a step of $1.3\times10^{-3}$ in the total mass at the restart that lasts to the end; after bound reductions of 0.13\% and 0.21\% on density and energy, the step is $3\times10^{-7}$ and stays below the six digits that the file prints. On MFC, \sysname{} moves 5 of 7 variables and makes the bubble volume, the mass of the first fluid and the mean pressure 15 to 67 times more accurate after 900 steps, with a restart file 0.004\% larger.

Exact-value tests can change the dynamics. Basilisk treats a cell as part of the interface when its volume fraction lies strictly between 0 and 1. At $\eo$, cuSZp3 stores the liquid, 90\% of the cells, as 0.999987, and 236,668 of the 262,144 cells become interface cells instead of 514. At $t = 3$ the bubble rises 0.8\% faster and its centroid lies 0.45\% higher, while the uncompressed restart matches the reference solution of the benchmark within $2\times10^{-4}$. A reduction of 0.07\% stores the liquid as $1 + 4\times10^{-8}$, and the interface and both benchmark quantities follow the uncompressed restart.

\begin{figure}[t]
  \centering
  \includegraphics{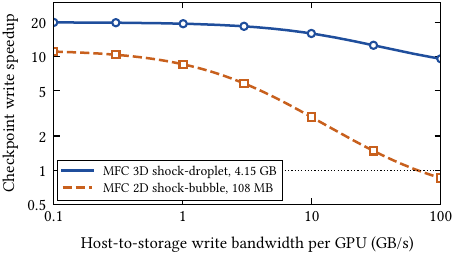}
  \caption{Lossy checkpoints keep their write speedup with \sysname{}, and the speedup grows with the checkpoint size. Modeled time to write an MFC checkpoint uncompressed, divided by the time to compress it with cuSZp3 and \sysname{} at $10^{-3}R$ and write the compressed stream: the 108\,MB checkpoint of the restarts in Figure~\ref{fig:restart} and a 4.15\,GB checkpoint of a 3D shock-droplet run on $637\times319\times319$ cells. As in MFC, which copies its state to host memory and writes it with MPI-IO, both paths copy their data from the GPU to the host over PCIe at the measured 57\,GB/s and then write it from the host to storage at the bandwidth on the horizontal axis; compression and decision times are measured.}
  \label{fig:ckpt}
  \Description{The modeled speedup decreases as storage bandwidth increases. The larger checkpoint retains a speedup across the plotted bandwidths.}
\end{figure}

A checkpoint is compressed again at every save, so we repeat the cycle and compare each chain with a chain of uncompressed restarts at the same times (Figure~\ref{fig:restart}). Athena++ restarts 30 times on $128^3$ cells, every 0.01 from $t = 0.10$ to $0.40$, Basilisk 8 times, every 0.25 from $t = 1$ to $3$, and MFC 6 times, every 300 steps from step 1,800 to 3,600. A bound relative to the range of each checkpoint moves the lattice at every save, so the repeated values receive a new shift each time and the error accumulates. Unlike the error growth studied for ZFP~\cite{fox2020stability} and by Gong et al.~\cite{Gong2025}, this accumulation comes from a lattice that moves between saves. In Athena++ the error of the total mass grows from $1.2\times10^{-6}$ after one restart to $3.5\times10^{-5}$ after 30 at $\eo = 10^{-5}R$ and reaches $4.4\times10^{-3}$ at $10^{-3}R$. If every save instead uses one absolute bound, computed once from the first checkpoint, the first compression moves the repeated values to lattice points, later compressions leave them there, and the error stays near its first value ($7.9\times10^{-4}$ after one and $8.5\times10^{-4}$ after 30 restarts at $10^{-3}R$). \sysname{} returns the repeated values to the lattice at every save and keeps the total mass 38 to 112 times more accurate than at $\eo$ after 30 restarts. In Basilisk the liquid becomes 0.999987 at every save, and after eight restarts the bubble rises 16\% slower than in the uncompressed chain. With \sysname{} the difference is $1.5\times10^{-5}$, below the $2\times10^{-4}$ that separates the uncompressed run from the reference solution of the benchmark. Across our 12 bounds, a single restart at $\eo$ stores the liquid below 1 at five bounds, and at $8.1\times10^{-4}R$ the bubble nearly stops. \sysname{} keeps the liquid within $5\times10^{-8}$ of 1 and the rise velocity within $2.3\times10^{-4}$ at every bound it moves. On the checkpoints of the three codes, the moves of \sysname{} raise the PSNR of the moved variables by 1.1 to 21.8\,dB.

Lossy checkpointing also saves time, and \sysname{} keeps this gain (Figure~\ref{fig:ckpt}). GPU codes such as MFC copy their state to host memory and write it from there, so compression shrinks both the copy and the write. We model two MFC checkpoints: the 108\,MB one of the restarts above and a 4.15\,GB one of a 3D run. At $10^{-3}R$, cuSZp3 shrinks them 11.4 and 20 times. \sysname{} changes these sizes by at most 0.005\%. At 1\,GB/s of storage bandwidth per GPU, the compressed checkpoints are written 8.6 and 19.4 times faster. cuSZp3 needs about 0.45\,ms per 15\,MB variable of the small checkpoint but only 0.8\,ms per 519\,MB variable of the large one. The small checkpoint therefore gains nothing above 66\,GB/s, while the large one is still written 9.5 times faster at 100\,GB/s.

%% file: tex/06_conclusion.tex
\section{Conclusion and Future Work}
\label{sec:conclusion}

The error bound of a lossy compressor is also a representation parameter. We identify five mechanisms with exact or parameter-free models across nine compressors. \sysname{} selects a better representation from a small sample without trial compression, format changes or relaxing the bound. It raises PSNR by up to 26.2\,dB at unchanged size, reduces median domain-mean bias from $0.16\eo$ to $0.005\eo$ on fields with repeated values, and reduces errors in simulation restart metrics by factors of 11 to 10,500.

There are several potential directions for future work. The mechanisms in this paper are not limited to scientific data compression, and we plan to extend them to a wider range of applications that quantize data, such as the quantization of LLM weights and KV caches. Fields with several heavy repeated values also remain challenging, since a single bound rarely suits all of them at once, and they hold most of the bias that remains (Section~\ref{sec:qoi}); finding better bounds for them is another direction. Integrating \sysname{} into parallel I/O libraries such as ADIOS2 and HDF5 would also let applications benefit from it without changes to their code.

%% file: tex/07_acknowledge.tex
\section*{Acknowledgments}
The authors used ChatGPT (OpenAI) and Claude (Anthropic) to assist with manuscript preparation and language editing. The authors verified all technical content and take full responsibility for the work.